%% file: main.tex
\documentclass[twocolumn]{aastex701}

\usepackage{graphicx}
\usepackage{color}
\usepackage{tcolorbox}
\usepackage{soul}
\usepackage{ragged2e} % for using the \justifying 
\usepackage{wrapfig}
\usepackage[rightcaption]{sidecap}

\newcommand{\lenstool}{{\tt{Lenstool}}}
\newcommand{\msun}{${\rm M}_\odot$}
\newcommand{\Lya}{Ly$\alpha$}
\newcommand{\lya}{Ly$\alpha$}

\newcommand{\arcname}{SDSS\,J1326$+$4806}
\newcommand{\zqso}{2.078}
\newcommand{\zcluster}{0.396} 
\newcommand{\separationKPC}{$1.42\pm0.09$} 
\newcommand{\timedelay}{$2450\pm160$} %days July 17
\newcommand{\timedelaydual}{$2230\pm 150$}  %days July 17
\newcommand{\magnificA}{$16.9_{-1.9}^{+1.4}$} % June 5 2026
\newcommand{\magnificB}{$9.6_{-1.0}^{+0.9}$} % June 5 2026

\newcommand{\PxA}	{$0.09_{-0.33}^{+0.12}$}
\newcommand{\PyA}	{$-0.16_{-0.81}^{+0.39}$}
\newcommand{\PeA}	{$0.09_{-0.01}^{+0.02}$}
\newcommand{\PthetaA}	{$135.10_{-3.59}^{+3.52}$}
\newcommand{\PrcA}	    {$63.6_{-19.7}^{+24.7}$}
\newcommand{\PsigmaA}	{$841_{-85}^{+106}$}
\newcommand{\PrcB}	    {$0.29_{-0.29}^{+0.62}$}
\newcommand{\PsigmaB}	{$297_{-10}^{+27}$}
\newcommand{\PcutB}	    {$154.6_{-62.5}^{+42.2}$}
\newcommand{\PrcC}	    {$0.39_{-0.35}^{+0.56}$}
\newcommand{\PsigmaC}	{$165_{-10}^{+24}$}
\newcommand{\PcutC}	    {$3.15_{-0.14}^{+1.19}$}
\newcommand{\PzB}	    {$1.91_{-0.07}^{+0.08}$}
\newcommand{\PzD}	    {$1.56_{-0.04}^{+0.04}$}
\newcommand{\Pcutgal}	{$3.05_{-0.04}^{+1.83}$}
\newcommand{\Psiggal}	{$162_{-35}^{+11}$}
\newcommand{\reducedchi}	{$1.1$}
\newcommand{\modelNparam}{$16$} %
\newcommand{\implanerms}{$0\farcs11$} %
\newcommand{\modelNconstraints}{60} %
 
\submitjournal{ApJ} 
\received{September 27, 2026}
\begin{document}

\title{Dual AGN Candidate in the Host of the Wide-Separation Lensed Quasar SDSS J1326+4806}

\author[0000-0002-7559-0864]{Keren Sharon}
\affil{Department of Astronomy, University of Michigan, 1085 S. University Ave, Ann Arbor, MI 48109, USA}
\email[show]{kerens@umich.edu}
\correspondingauthor{Keren Sharon}

\author[0000-0003-2200-5606]{Håkon Dahle}
\affiliation{Institute of Theoretical Astrophysics, University of Oslo, P.O. Box 1029, Blindern, NO-0315 Oslo, Norway}
\email{hakon.dahle@astro.uio.no}

\author[0000-0003-1370-5010]{Michael D. Gladders} % 
\affiliation{Department of Astronomy and Astrophysics, University of Chicago, 5640 South Ellis Avenue, Chicago, IL  60637, USA}
\affiliation{Kavli Institute for Cosmological Physics, University of Chicago, Chicago, IL 60637, USA}
\email{gladders@astro.uchicago.edu}

\author[0000-0003-3302-0369]{Erik Solhaug}
\affiliation{Department of Astronomy and Astrophysics, University of Chicago, 5640 South Ellis Avenue, Chicago, IL 60637, USA}
\affiliation{Kavli Institute for Cosmological Physics, University of Chicago, 5640 South Ellis Avenue, Chicago, IL 60637, USA}
\email{eriksolhaug@uchicago.edu}

\author[0000-0002-1616-1701]{Adi Foord}
\affil{Department of Physics, University of Maryland Baltimore County, 1000 Hilltop Cir, Baltimore, MD 21250, USA}
\email{}

\author[0000-0003-1074-4807]{Matthew B. Bayliss}
\affiliation{Department of Physics, University of Cincinnati, Cincinnati, OH 45221, USA}
\email{matthew.bayliss@uc.edu}

\author[0000-0001-9978-2601]{Aidan P. Cloonan}\thanks{NSF Graduate Research Fellow}
\affiliation{Department of Astronomy, University of Massachusetts, Amherst, MA 01003, USA}
\email{}

\author[0000-0001-5097-6755]{Michael K. Florian}\affiliation{Eureka Scientific 2452 Delmer Street Suite 100 Oakland, CA 94602-3017}
\email{mkf314@gmail.com}

\author[0000-0003-4470-1696]{Kate Napier}
\affiliation{Kavli Institute for Particle Astrophysics and Cosmology, Department of Physics, Stanford University, Stanford, CA 94309, USA}
\affiliation{SLAC National Accelerator Laboratory, Menlo Park, CA 94025, USA}
\email{kanapier@umich.edu}

\author[0000-0002-7627-6551]{Jane R. Rigby}
\affiliation{Astrophysics Science Division, Code 660, NASA Goddard Space Flight Center, 8800 Greenbelt Road, Greenbelt, MD 20771, USA}
\email{jane.r.rigby@nasa.gov }

\author[0000-0002-9204-3256]{T.\ Emil Rivera-Thorsen}
\affiliation{The Oskar Klein Centre, Department of Astronomy, Stockholm University, AlbaNova, 10691 Stockholm, Sweden}
\email{trive@astro.su.se}

\author[0000-0003-1815-0114]{Brian Welch}
\affiliation{International Space Science Institute, Hallerstrasse 6, 3012 Bern, Switzerland}
\email{brian.welch@issibern.ch}

%\author[]{others}\affiliation{affil}
%\email{}

\begin{abstract}
The first space-based imaging of the wide separation lensed quasar \arcname\ at redshift $z=2.078$ reveals that its host is a spectacular face-on spiral galaxy. 
$0\farcs63$ from the central quasar (\separationKPC\ kpc unlensed), appears a second barely resolved emission clump.
Based on the high resolution space-based imaging and lensing analysis, we argue that the host galaxy of \arcname\ harbors a candidate \textit{dual AGN}, which, if confirmed, will be the closest-separation dual AGN known at $z>0.5$, and the only dual AGN known that is gravitationally lensed.
We present the first space-based lens model of the system, based on constraints from the resolved host galaxy and three other background lensed sources, from JWST and HST images and Keck spectroscopy. 
We report model-predicted magnifications (\magnificA, \magnificB\ for images A, B of the central lensed quasar, respectively), and predicted time delay (\timedelay~days), which are consistent with the preliminary measurement from our ongoing monitoring campaign using the Nordic Optical Telescope. The strong photometric variability and long time delay offer an excellent future opportunity for precise mass measurement of the central supermassive black hole of \arcname\ through reverberation mapping. 

\end{abstract}


\section{Introduction} 

%%%%%%%%%%%
%Background
%%%%%%%%%%%
Most massive galaxies harbor a $10^6$-$10^9$\msun\ central supermassive black hole \citep[SMBH;][]{Magorrian98}, whose mass is correlated with the stellar mass and velocity dispersion of its host galaxy through their symbiotic coevolution \citep{gultekin2009,Kormendy2013}.
One of the main predictions of the classical model of hierarchical galaxy formation and evolution is that the later stages of galaxy evolution are governed by mergers \citep{White1978}. 
During the merger process, the SMBHs of two merging galaxies progressively sink due to dynamical friction in the stellar bulge of the post-merger galaxy; the SMBHs then lose orbital energy and angular momentum through three-body encounters, and finally coalesce into a single black hole following the emission of gravitational waves \citep{Volonteri2003,Colpi2014}. \textit{Dual active galactic nuclei (AGN)}, with typical (projected) separations of $1-30$~kpc, are defined as the intermediate stage when the two AGN, powered by accretion onto two SMBHs in a single galaxy or an interacting system, are not yet mutually gravitationally bound \citep{derosa2019}. These systems will eventually evolve to become \textit{binary AGN}: the last, gravitationally-bound stage of the merger, with sub-kpc separations and Keplerian orbits \citep{Begelman1980}. Binary AGN at this final stage are predicted to dominate the low-frequency gravitational waves to be detected by the Pulsar Timing Array and LISA \citep{Agazie2023}.

\begin{figure}[]
\includegraphics[width=1\linewidth]{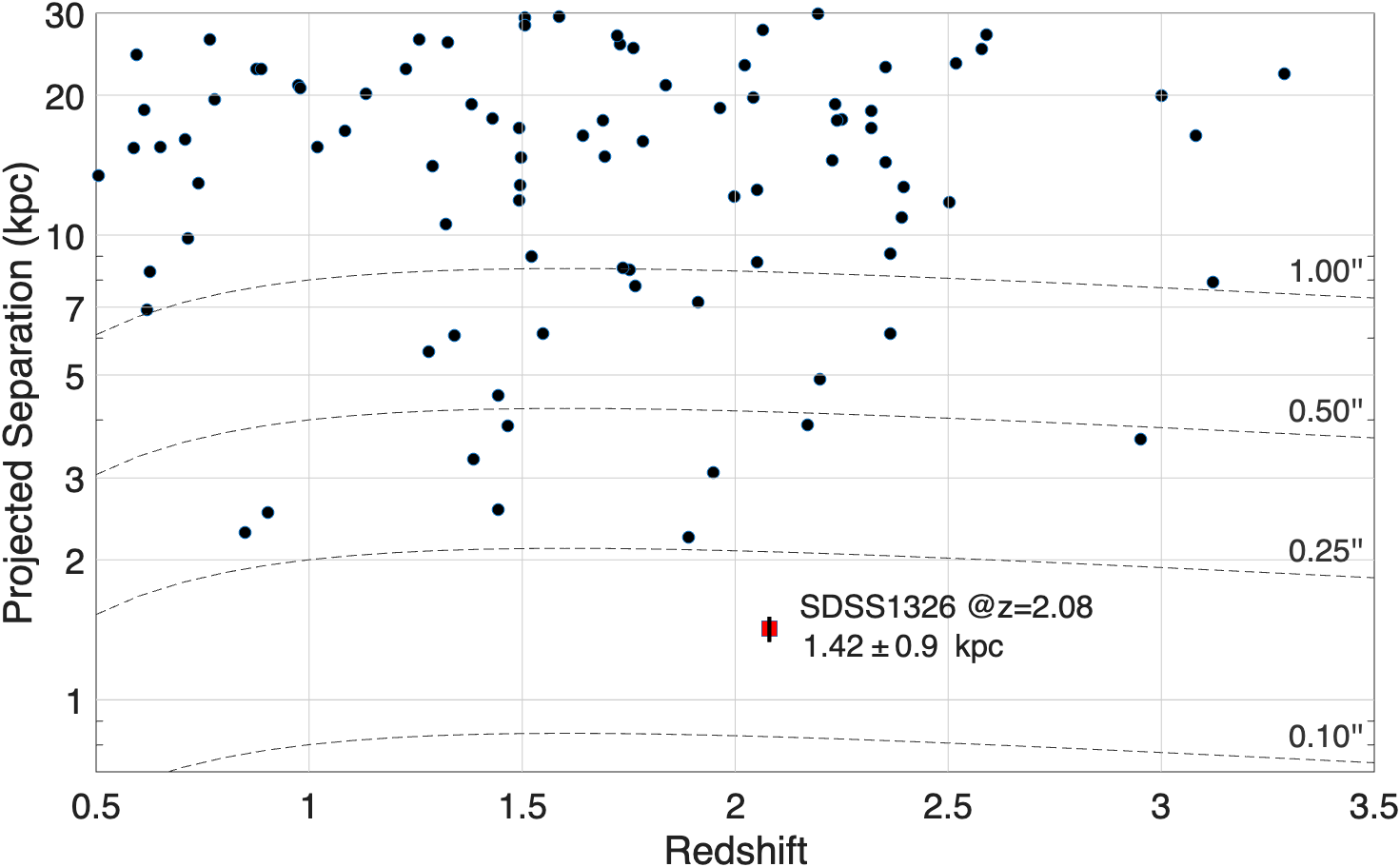}
    \caption{\justifying
    {The projected separation of all confirmed dual AGN above $z=0.5$ with separation $<$30 kpc, plotted against redshift, illustrates the dearth of observed dual AGN with small separation. The figure is adapted from \cite{Mannucci2023}; black data-points are from the literature (see \cite{Mannucci2023} and references therein). If confirmed, the candidate lensed dual AGN \arcname\ (red) will become the closest separation known at cosmic noon, with a separation of \separationKPC~kpc.}}
    \label{fig:dual}
\end{figure}

Observations of dual AGN can test predictions from theories of hierarchical structure formation such as the role of mergers in AGN evolution, SMBH demography, fueling, and AGN feedback. Dual AGN with small separations (of 1-3 kpc) are particularly interesting, as they provide information on the initial conditions of the merging process for predictions and interpretations of future gravitational wave results \citep{DeGraf2024, chen2023}.
Models of SMBH and galaxy coevolution predict that small-separation dual AGN ($<10$ kpc) should be common at $z > 0.5$, where the merging rate is higher than in the local Universe \citep{Volonteri2003}.  However, only a few such systems are known (\citealt{Mannucci2023}; \autoref{fig:dual}), since current wide surveys do not reach the needed sub-arcsecond resolution.

Searches for dual AGN typically employ a multi-wavelength approach and/or a combination of imaging and spectroscopy to discover close pairs, and confirm them as dual AGN in both velocity and spatial separation. Dual AGN were discovered and confirmed using space-based imaging and spectroscopy \citep[e.g.,][]{mannucci2022NatAs,Chen2025,gross2025}, adaptive-optics assisted integral field unit spectroscopy \citep{Scialpi2024}, HST \citep{wang2025}, and JWST \citep{Perna2025A}. 

\begin{figure*}[]
    \centering
    \includegraphics[width=0.53\linewidth]{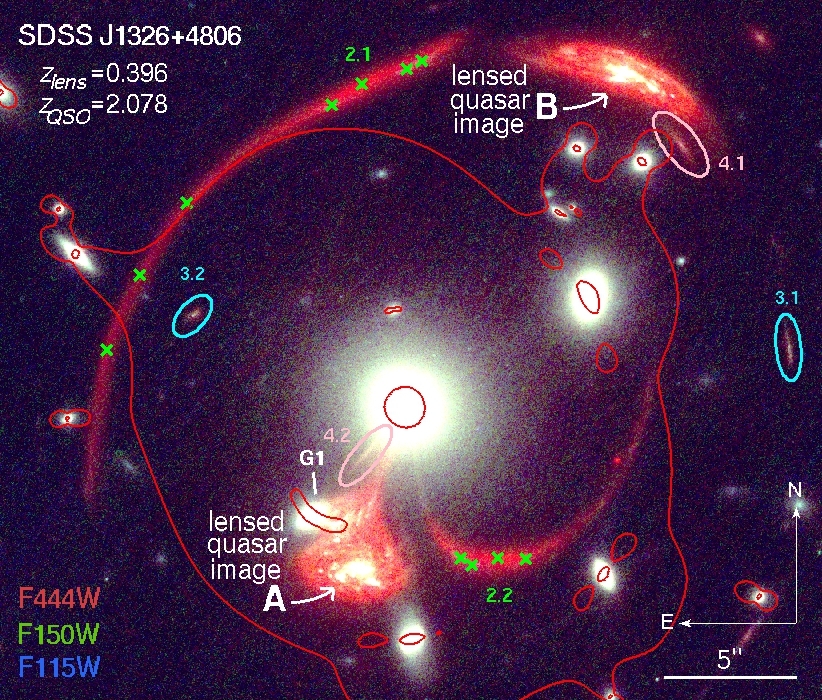}
    \includegraphics[width=0.452\linewidth]{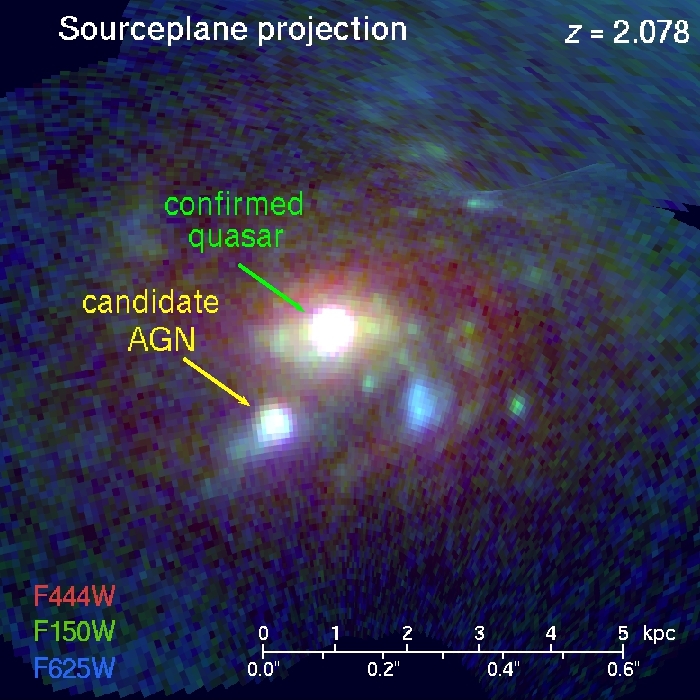}
    \caption{\textit{Left:} NIRCam composite image of the field of \arcname\ reveals the resolved host galaxy of the lensed quasar (labeled A, B). Critical curves from the best-fit lens model are plotted in red, for the redshift of the quasar. The arcs from secondary lensed sources 2, 3, and 4 are labeled, and clumps used as constraints in source 2 are marked with $\times$ symbols.  \textit{Right}: The ``de-lensed'' image of the quasar host, generated by projecting image A through the lens model (the NIRCam+HST rendition is scaled to show details within the host). The source-plane distance between the central quasar and the candidate companion AGN is \separationKPC~kpc. See \autoref{fig:clumps} for identifications of emission clumps and their mapping between the two images of the host.  
    }
    \label{fig:cluster}
\end{figure*}

\begin{figure}[]
    \centering
    \includegraphics[width=1.0\linewidth]{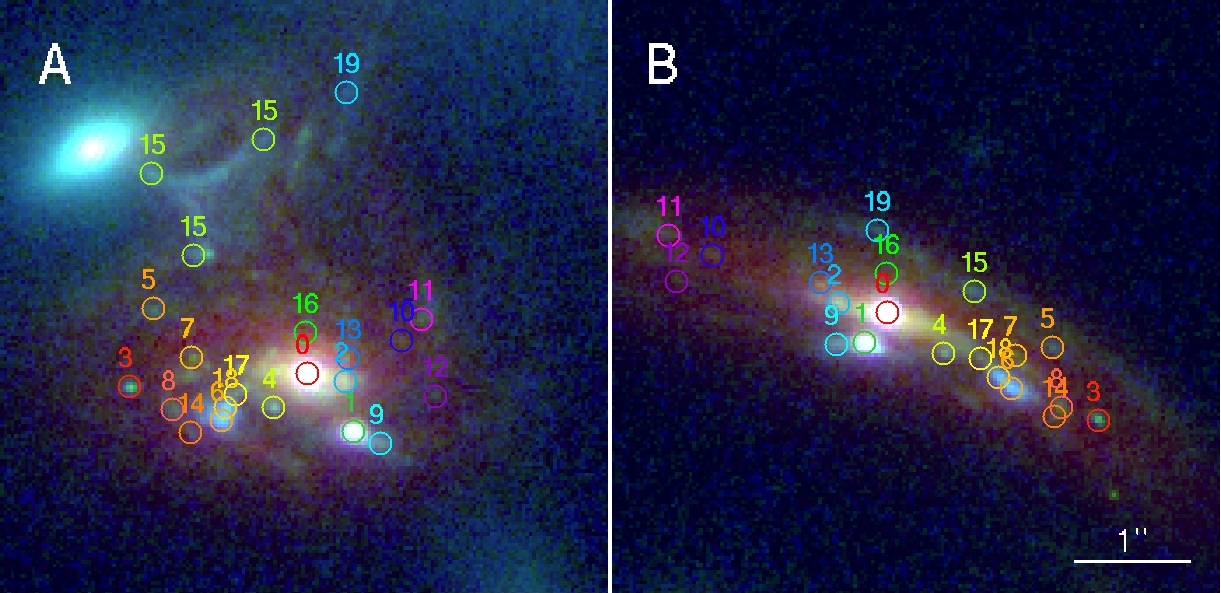}
    \caption{Clumps identified and mapped between the two full images of the host of \arcname, and used as constraints in the lensing analysis. Filters and scaling are the same as in the right panel of \autoref{fig:cluster}.   
    }
    \label{fig:clumps}
\end{figure}

In this paper, we report a candidate low-separation (\separationKPC~kpc) dual AGN at $z=\zqso$. The host of the candidate dual AGN is \arcname, a quasar strongly lensed by a foreground cluster of galaxies at $z_{lens}=\zcluster$ \citep{shu2019}. We show that the morphology of the candidate in space-based imaging is consistent with two point sources, and present the gravitational lensing modeling that was used to measure the source-plane distance between the two candidate AGN. 

The paper is organized as follows. \autoref{sec:target} describes \arcname; in \autoref{sec:data} we present the new JWST, HST, and Keck observations of the system; in \autoref{sec:galfit} we present morphological decomposition of the host galaxy; the lensing analysis is described in \autoref{sec:lensing}; photometry and results from the monitoring campaign are presented in \autoref{sec:monitoring}. Finally, we discuss the implications of the results and future work in \autoref{sec:discussion}.

% units and cosmology
Throughout this work we assume a flat cosmology with $\Omega_{\Lambda} = 0.7$, $\Omega_{m}
=0.3$, and $H_0 = 70$ km s$^{-1}$ Mpc$^{-1}$. Magnitudes are reported in the AB system unless otherwise stated. 

\section{\arcname}\label{sec:target}
The host of the candidate dual AGN, \arcname, is a wide-separation lensed quasar (WSLQ), a class of gravitationally-lensed quasars where the separation between multiple images is $>10$\arcsec\ due to lensing by the deep potential well of a foreground cluster or group of galaxies. This WSLQ was first discovered and identified as such by \cite{shu2019} in a systematic search for AGN in Gaia and unWISE.
The $z=\zqso$ quasar is lensed by a foreground cluster of galaxies at $z_{lens}=\zcluster$ \citep{shu2019} into two images, separated by $21\farcs06$. The brighter image, A, was classified in the SDSS-DR14 catalog as a quasar, measuring g=$20.9\pm0.03$ mag \citep{paris2018}.

\cite{cloonan25} measured the physical properties \arcname\ as part of a broader study of six WSLQs. They used the 
Mg\,II broad emission line and the continuum luminosity to estimate the SMBH mass of 
\arcname, $\log(M_{BH}/M_{\odot})=8.29 \pm 0.33$, 
using the scaling relations of \cite{Trakhtenbrot12}.

Photometric monitoring reveals the quasar to be strongly variable, with $\sim1.8$ magnitude changes in brightness over a year (see \autoref{sec:monitoring}); its brightness and variability makes it an excellent target for time-delay measurement of the Hubble constant \citep[e.g.,][]{napier2023}. 

The first multiband space-based imaging of this lensed quasar (\autoref{fig:cluster}) reveal its host galaxy in all its glory: a resolved, face-on spiral containing clumps of star formation, dust lanes, and distinct spiral arms. The quasar, which outshines the galaxy in optical ground-based data \citep{shu2019}, clearly appears as a bright point source at the center of the galaxy. A second point-like source is prominent, with a projected angular distance of $0\farcs63$ from the central quasar ($0\farcs33$ in the less-magnified image B). 

\section{Data}\label{sec:data}
\arcname\ was observed as part of a joint HST and JWST program, PID\# HST-GO-17726 and PID\# JWST-GO-6675 (``Time delay cosmography with strong cluster lenses'', PI: Dahle; \citealt{2024hst..prop17726D,2024jwst.prop.6675D}). The program obtained multiband HST imaging of three WSLQs that were not previously observed by HST, and also obtained new JWST NIRCam imaging of the full sample of eight targets, which were all the WSLQs known and confirmed at the time of the proposal in 2024. 
The HST and JWST data used in this paper can be found in MAST:\dataset[10.17909/p8kc-3z48]{http://dx.doi.org/10.17909/p8kc-3z48}.

HST observations of \arcname\ took place with ACS/F625W on 2024 Dec 24 (total integration time of 4016~s), ACS/F475W on 2025 Dec 26 (4016~s), and WFC3-UVIS/F390W on 2026 March 1 (5216~s). Each two-orbit ACS observation was split into eight dithered sub-exposures to allow for sub-sampling and better modeling of the PSF in the drizzle process, using the ACS-WFC-DITHER-BOX dither pattern. For WFC3-UVIS, a total of four sub-exposures were made across two orbits, using a WFC3-UVIS-GAP-LINE dither pattern, and 7 e$^-$ post flash to mitigate Charge Transfer Efficiency (CTE) losses. 

JWST observations were executed on 2025 Feb 23 with NIRCam, using F115W (total integration time of 601~s) and F150W (429~s) on the short wavelength channel, each simultaneously with F444W on the long wavelength channel (1030~s).

% KS reduced the HST data
Data reduction of the HST imaging followed standard procedures within Drizzlepac \citep{drizzlepac,astrodrizzle}. 
Starting with the flat-fielded and CTE-corrected files, we combined all the subexposures of each filter using AstroDrizzle, with parameters  \texttt{bits=64+32+256}, \texttt{driz\_cr\_snr=3.5 3.0},  \texttt{driz\_cr\_scale=1.2 0.7} for ACS, and \texttt{bits = 576+256} \texttt{driz\_cr\_snr=8.0 5.0}, \texttt{ driz\_cr\_scale = 2.5 0.7} otherwise. The data were aligned to a common pixel frame with the processed NIRCam F115W image as \texttt{final\_refimage}, using the routines \texttt{TWEAKREG} and \texttt{TWEAKBACK} to refine the WCS registration between the HST and JWST imaging. 

% JWST reductions by MG
JWST/NIRCam data were reduced using the JWST pipeline version 1.16.0 \citep{Bushouse.ver1.16.0}. Level~3 exposures in all filters were resampled and aligned to a common $0\farcs03$ grid using \texttt{final\_pixfrac=0.8}.  
In addition to the standard pipeline, we corrected the 1/f noise using a custom procedure that was applied to the individual level 2A ``RATE" files. The custom 1/f noise correction is described in \cite{Florian2025_2222}. 
The final reductions have pixel scale of $0\farcs03$ per pixel, and are aligned North up. The left panel of \autoref{fig:cluster} shows a NIRCam color-composite image of a $\sim26\farcs2\times30\farcs8$ field covering the cluster core, the two images of the lensed quasar, and other lensed features. \autoref{fig:clumps} shows a zoomed-in view of images A and B of the host galaxy, using NIRCam F444W, F150W, and HST/ACS F625W. 

% KCWI reduction & analysis ES
We observed \arcname\ with the Keck Cosmic Web Imager \citep[KCWI;][]{Morrissey2018} on Keck\,II, on 2025 March 1 and 2 in clear conditions using the large slicer and the BL and RL gratings with 12 dithered pointings for a total exposure time of 15180\,s (4.22 hrs). We configured the BL grating for central wavelength $4600$\AA\ and the RL grating for $7150$\AA, providing continuous wavelength coverage across $3650-9000$\AA. The raw datacubes were reduced using the KCWI Data Reduction Pipeline  \citep[\texttt{kcwi\_drp};][]{Neill:2023}. The resulting datacubes retained a significant illumination gradient which we corrected using the method outlined in \citet{Nielsen:2022}. The reduced data cubes were then aligned using a custom python script and coadded using \texttt{Montage} \citep[][]{Berriman:2008}.
A full analysis of the KCWI observation and data reduction will be presented in E. Solhaug et el. (2026, in preparation); for this paper, we used the KCWI data for spectroscopic confirmation and redshift measurement of one of the secondary lensed sources in this field (see \autoref{sec:arcs}). 

\section{Morphological Decomposition}\label{sec:galfit}
\begin{figure}[]
\includegraphics[width=1\linewidth]{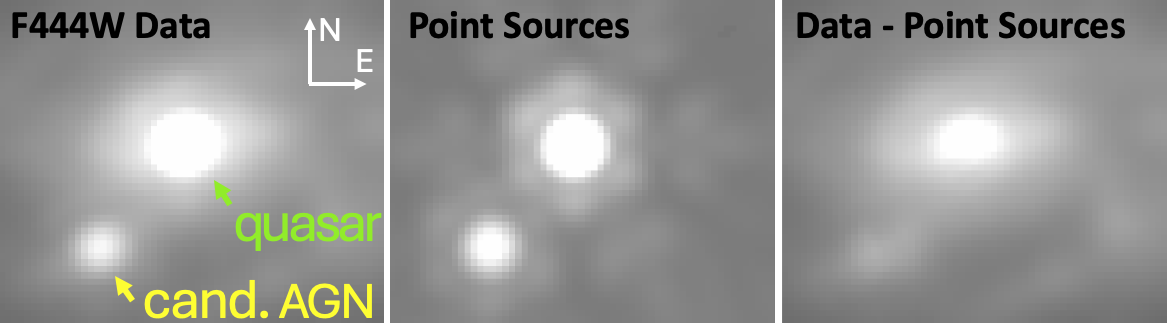} 
%\vspace{-0.2in}
\caption{A \texttt{GALFIT} decomposition of the image as extended emission plus two point sources confirms that the candidate AGN has an unresolved component. The field of view is $1\farcs8\times1\farcs5$, and is flipped horizontal direction for easier comparison to the source image in the right panel of \autoref{fig:cluster}.}
\label{fig:pointsource}
\end{figure}

We used \texttt{GALFIT} \citep{peng2002,peng2010} to model the candidate dual AGN pair in the more magnified image A of the lensed host galaxy. The image decomposition process is described in \cite{Florian2025_2222}. \autoref{fig:pointsource} shows a {$1\farcs8 \times 1\farcs5$} cutout around image A in F444W, the dual point source model, and a difference image (model subtracted from the data), showing the underlying emission. The decomposition indicates that the candidate secondary SMBH is well described as a point source embedded in a region of extended emission, confirming that it has an unresolved component, consistent with an AGN. The best fit indicates that the candidate AGN is 1.3 mag fainter than the central quasar. 

\section{Gravitational Lensing Analysis}\label{sec:lensing}
To determine the unlensed separation between the central quasar and the candidate AGN, we produced a lens model based on the space-based imaging from HST and JWST described in \autoref{sec:data}, and projected the host galaxy to the source plane. 

We used the public gravitational lens modeling software \lenstool\ \citep{jullo07} to model the foreground lens. \lenstool\ uses Monte Carlo Markov Chain sampling to explore the parameter space and identify the best-fit solution. The model assumes that the lens plane can be modeled as a combination of several parametric mass halos; the best fit model is determined by minimization of the scatter between observed and predicted multiple images of several lensed background sources. 

We modeled the lens with pseudo-isothermal mass distribution halos (dPIE, also referred to in \lenstool\ literature as PIEMD; \citealt{eliasdottir07}). Each of these parametric halos has seven parameters: position [$x$ $y$], ellipticity $e$, position angle $\theta$, normalization $\sigma_0$, a core radius $r_{core}$ and a truncation radius $r_{cut}$. 
We supplemented the dark matter potential of the lensing cluster with perturbations from cluster-member galaxies, which were identified photometrically using the red-sequence technique \citep{gladdersyee2000}. The galaxy-scale halos were also assumed to be dPIE, with profile parameters scaled to their luminosity using scaling relations as described in \cite{jullo07} and positional parameters ($x$, $y$, $e$, $\theta$) fixed to their stellar light properties in F115W as measured with Source Extractor \citep{sextractor}. 
The lens model is constrained by the positions and redshifts (where available) of multiple images of the same background sources, which are described in \autoref{sec:arcs}. The total number of constraints is \modelNconstraints.
The lens model has \modelNparam\ free parameters, including the unknown redshifts of two of the background sources. The best-fit model has an image-plane rms of \implanerms. The model parameters and their uncertainties, derived from the MCMC sampling of the parameter space, are tabulated in \autoref{tab:lensmodel}.

\begin{figure}[]
    \centering
    \includegraphics[width=0.8\linewidth]{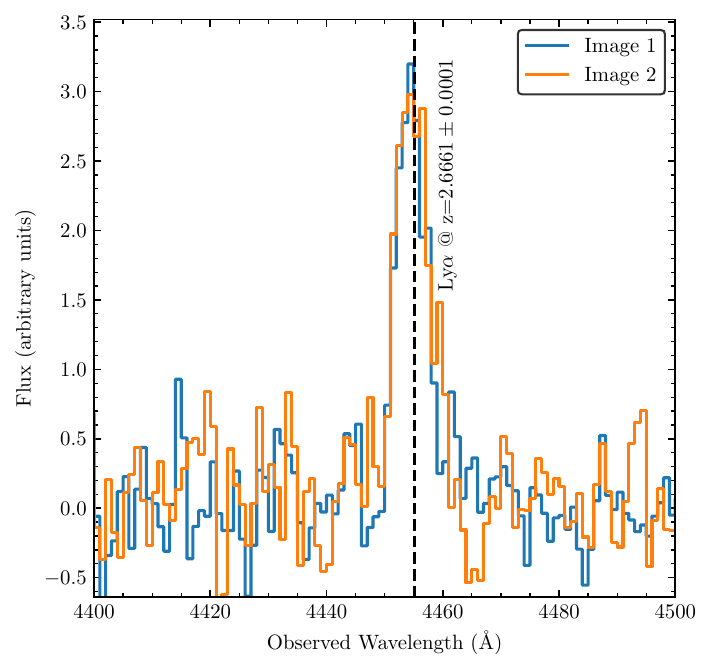}
    \caption{Spectroscopic confirmation of Source~3 at $z_{spec}=2.6661\pm0.0001$, from a strong \lya\ line in both images of the source in the KCWI IFU spectra.  
    }
    \label{fig:kcwi}
\end{figure}

\subsection{Arcs}\label{sec:arcs}
Lensing constraints include clumps in each of the two lensed images of the host (shown in \autoref{fig:clumps}), plus three other galaxies each with two multiple images (labeled 2.1-2, 3.1-2, 4.1-2 in \autoref{fig:cluster}). We report a spectroscopic redshift measurement of one of the secondary lensed sources, below. The positions of all the constraints are tabulated in \autoref{tab:arcs}.

JWST imaging reveals that the quasar host is a face-on spiral with ample substructure, lensed into two images, image A appearing south of the BCG and image B to the northwest, and a partial radial arc extending from the BCG towards the south image. A cluster-member galaxy (labeled G1) near image A is responsible for additional multiplicity of a small part of a spiral arm nearby. We identified 19 individual emission clumps in the host that can be reliably mapped between the lensed images (see \autoref{fig:clumps}). 

Source~2 is strongly lensed into two highly distorted giant arcs, most of which is only visible in the JWST/NIRCam bands that are redder than F115W. Some blue emission clumps in the arcs are detectable in all JWST and HST bands, as blue as F390W. We matched four emission clumps between the two images of the source, as well as one clump at the tail end of image 2.1 with higher multiplicity due to influence from a nearby galaxy. The lensing constraints in these arcs are marked with green $\times$ symbols in \autoref{fig:cluster}. Since a spectroscopic redshift was not measured for this galaxy, we leave its redshift as a free parameter in the lens model. 

Source~3 has two images, one east and one west of the cluster core. We spectroscopically confirmed both images with KCWI spectroscopy, measuring a source redshift of $z_{spec}=2.6661\pm0.0001$ from \Lya; a zoom-in on the \Lya\ line in the spectra of both images can be seen in \autoref{fig:kcwi}. We use two clumps in each image as lensing constraints. 

Source~4 is lensed into a radial arc extending from the BCG to the southeast, with a counter image near image~B of the quasar host. The two images have similar colors and surface brightness, and their appearance is consistent with expectation from lens modeling based on the other secure arcs. Source~4 does not have a spectroscopic redshift, so its redshift is left as a free parameter in the model. 

\subsection{Lensing Results}\label{sec:results}
\paragraph{Source plane morphology} 
The right panel of \autoref{fig:cluster} shows a source-plane projection of image A of the host, produced by de-lensing the JWST+HST pixels through the best-fit lens model, using the lensing equation $\vec\beta=\vec\theta - \alpha(\vec\theta)$, where $\vec\beta$ is the source position, $\vec\theta$ is the image position, and $\alpha(\vec\theta)=\vec\nabla\psi$ is the deflection map for the source redshift, derived from the lensing potential $\psi$. We used the built-in \lenstool\ function \texttt{cleanlens}. Because of the low level of lensing distortion, the morphology of the host galaxy in the source plane appears similar to the observed image-plane morphology of image A (except for its opposite mirroring parity). We find that the source-plane separation between the quasar core and the candidate second AGN is \separationKPC~kpc -- smaller than any known dual AGN at $z>0.5$ (see discussion in \autoref{sec:discussion}).

\paragraph{Magnifications}
The model-predicted magnifications are \magnificA, \magnificB\ for images A, B, respectively, measured at the center of the central quasar images. The $1\sigma$ statistical uncertainties are derived from a set of 200 lens models, which were drawn from the MCMC sampling of the parameter space.  We provide a magnification measurement at the locations of the candidate dual AGN as well as each clump in the host galaxy and secondary sources, in \autoref{tab:arcs}.

\paragraph{Time Delays}\label{sec:time}
We used the lens model to calculate the excess arrival time surface, also known in the literature as the Fermat potential, which is described by \citep[e.g.,][]{Schneider85}: 
\begin{equation}\label{eq.dt}
\tau(\vec\theta,\vec\beta) = \frac{1+z_l}{c}\frac{D_{l}D_{s}}{D_{ls}}\bigg[\frac{1}{2}(\vec\theta-\vec\beta)^2-\psi(\vec\theta)\bigg],
\end{equation}
where $\vec\theta$, $\vec\beta$, and $\psi$ are defined above; 
$z_l$ is the lens redshift; and $D_{l}$, $D_{s}$ and $D_{ls}$ 
are the angular diameter distances to the lens, to the source,
and from the lens to the source, respectively.
%and $\psi$ is the lensing potential. 
A strongly-lensed source will form multiple images in stationary points in this surface, i.e., maximum, minimum, and saddle points.  
The difference, $\Delta\tau = \tau(\vec\theta_1,\vec\beta)-\tau(\vec\theta_2,\vec\beta)$, gives the predicted time delay between two images of a strongly-lensed source.

\begin{figure}[]
%\begin{figure}
\includegraphics[width=1\linewidth]{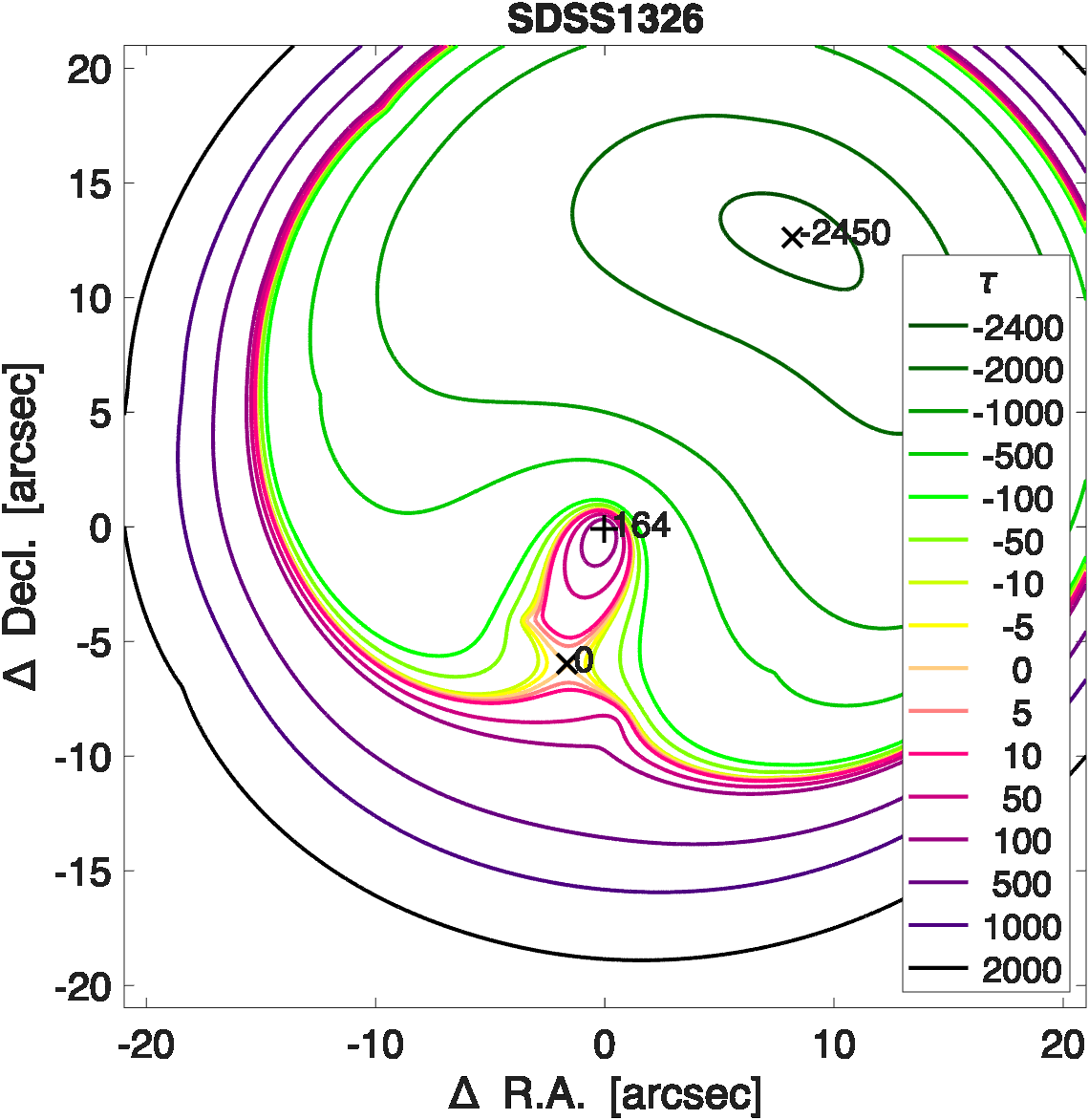}
    \caption{\justifying
    The Fermat potential, measured relative to image A. Multiple images of the same source appear in stationary points in this potential, in units of observer-frame days. The observed positions of the central quasar are marked with $\times$ symbols. An unobserved demagnified images is predicted behind the BCG, marked with a $+$ symbol. The model-predicted time delay, \timedelay\ days, is consistent with current estimates from photometric monitoring. The figure is centered on the reference coordinates given in \autoref{tab:arcs}.}
    \label{fig:fermat}
%\end{figure}
\end{figure}

The arrival time surface relative to image A of the central quasar of \arcname\ is shown in \autoref{fig:fermat}. 
We find that image B of the quasar leads image A by \timedelay\ days. An unobserved demagnified central third image of the quasar is predicted to arrive $164$~days after image A.

For the candidate secondary AGN, the time delay between its two images is predicted to be \timedelaydual~days -- $\sim 220$~days shorter than the time delay between the images of the primary quasar. 

\section{Photometric Monitoring}\label{sec:monitoring}

Photometric monitoring of \arcname\ has been ongoing since early December 2019 using the 2.56\,m Nordic Optical Telescope (NOT) at Roque de Los Muchachos Observatory, La Palma, Spain. At each monitoring epoch, we obtained 3$\times 150$\,s exposures ($3\times 300$\,s during the first two monitoring seasons) in the SDSS g$'$-band using the Andalucia Faint Object Spectrograph and Camera (ALFOSC) instrument. ALFOSC is equipped with a $2048^2$ pixel e2V CCD detector with 32-bit intensity resolution and
a pixel scale of $0\farcs 2138$ pixel$^{-1}$. The annual visibility period of \arcname\ from La Palma extends from mid-November until early September, and an average of 20 NOT imaging epochs were obtained during each visibility period, with a cadence of $\sim 2$ monitoring epochs per month.

\begin{figure}[]
\includegraphics[width=1\linewidth]{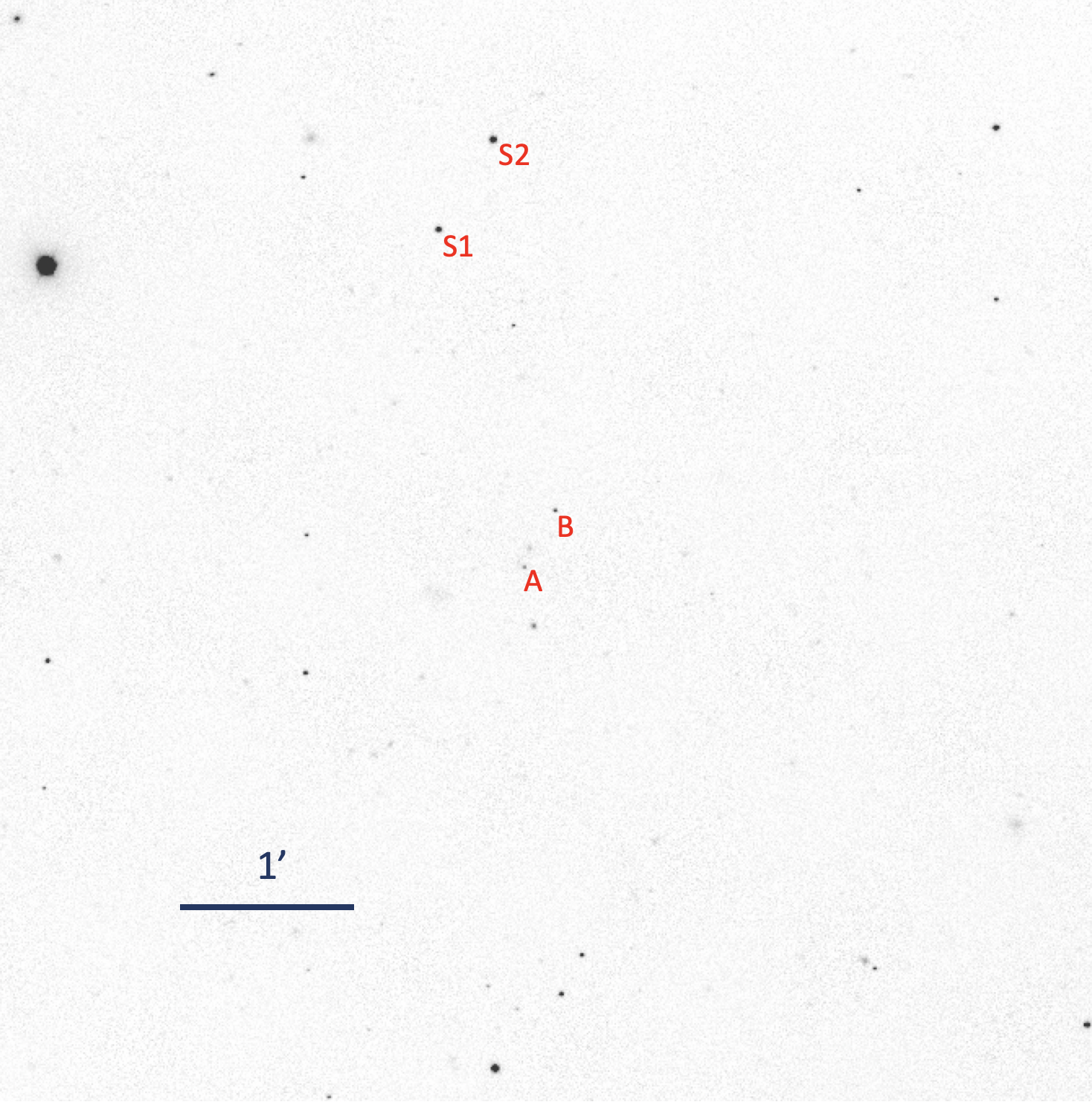}
\caption{\justifying
A single 150\,s ALFOSC g'-band exposure, with the two quasar images and the photometric calibration stars S1 and S2 labeled. North is up and East to the left. }
\label{fig:compstars}
\end{figure}

\begin{figure*}[]
\centering
\includegraphics[width=0.45\linewidth]{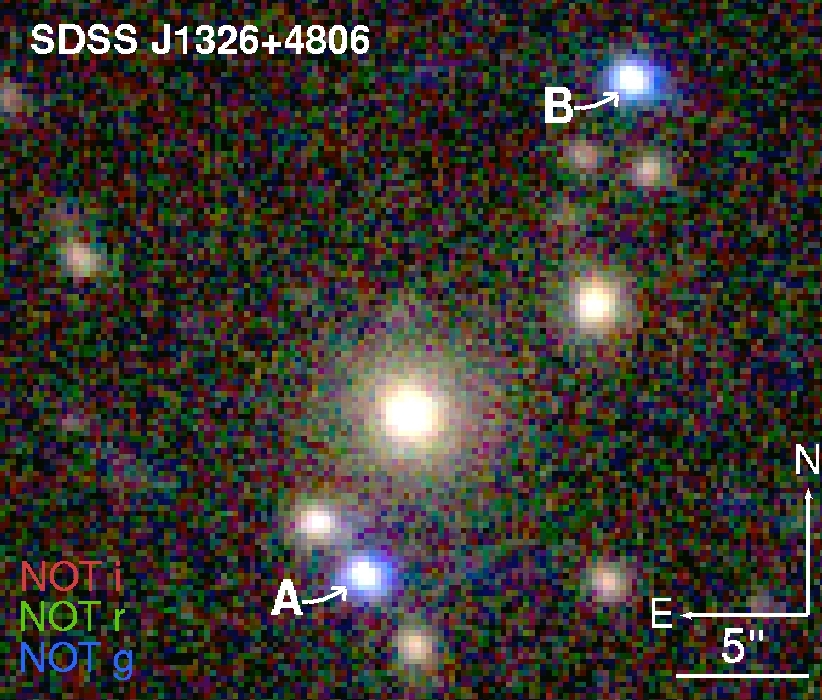}
\includegraphics[width=0.5\linewidth]{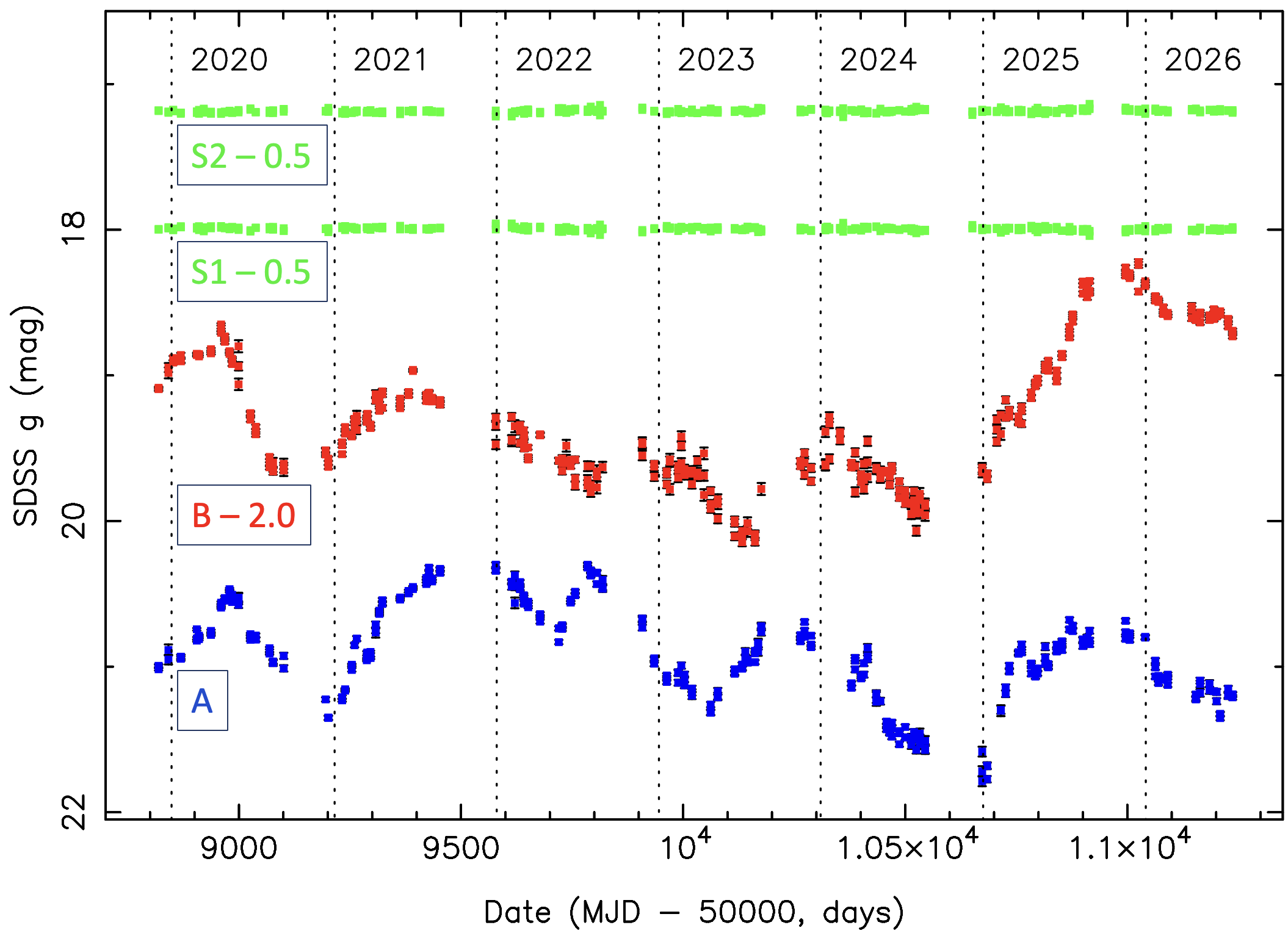}
\caption{\textit{Left:} Ground-based imaging in $gri$ (300 s exposure in each filter) observed with the ALFOSC camera on the Nordic Optical Telescope, in 2019 December 12 ($g$) and 29 ($r$,$i$). Arrows mark the two images of the WSLQ. The central quasar dominates the optical light measured in our photometric monitoring; the host galaxy, which is clearly visible in the IR from the ground \citep{cloonan25}, is invisible in the optical ground-based data. \textit{Right:} NOT $g$-band light curves of quasar image A (blue) and B (red), together with the photometric comparison stars S1 and S2 (green). For clarity, the light curves of image B and both comparison stars are shifted in magnitude as indicated in the plot.}
\label{fig:lightcurve}
\end{figure*}

The g$'$-band filter was selected to maximize the signal-to-noise of the quasar images relative to early-type galaxies in the $z=0.396$ lens cluster. We measured the flux of the two lensed quasar images using aperture photometry with a $0\farcs94$ diameter aperture. To calibrate the flux, we used two blue field stars;
Gaia~DR3~1552839520290535808 and Gaia~DR~3~1552839520290536064, labeled as S1 and S2, respectively in \autoref{fig:compstars}. The variability of these stars was found to be negligible, as the rms brightness fluctuations of each star with respect to the average brightness of the pair was measured to be $\lesssim 0.01$\, mag (cf.\ their light curves shown in \autoref{fig:lightcurve}). By comparison, the lensed quasar was measured to fluctuate by up to $1.8$ magnitudes on time scales of $\sim$1\,yr, with the strongest brightening episode occurring in quasar image B between late 2024 and late 2025 (see \autoref{fig:lightcurve}). This brightening is most likely dominated by a flux increase in the confirmed quasar rather than the candidate AGN: While the dual AGN is not resolved in our ground-based monitoring images, we would expect to see a shift in the common centroid towards the candidate AGN if it were responsible for the brightening. This is not observed; instead we measure a slight shift towards the candidate AGN for both the A and B images when they are within $\sim 1$\, magnitude of their faintest observed levels. This is consistent with a scenario in which the g$'$-band flux variations are dominated by the confirmed quasar in the host galaxy center. The relative level of variability of the two components of the candidate dual AGN will be further determined by upcoming multi-epoch JWST imaging (see \autoref{sec:future}). 

WSLQs with long time delays offer unique opportunities to predict the brightness fluctuations of a lensed quasar image years in advance. Based on the model-predicted A-B time delay we expect that the $1.8$\,mag brightness surge already observed for image B will repeat for image A in 2032/33. This could enable a precise measurement of the SMBH mass of the confirmed quasar through reverberation mapping \citep{blandford1982,peterson1993,peterson2014}, as demonstrated for the WSLQ SDSS\,J2222$+$2745 by \cite{williams21a,williams21b}. The only published mass estimate for \arcname\ is $\log(M_{\rm BH}/M_{\sun}) = 8.29 \pm 0.33$, which places this quasar slightly below the ``local'' ($z\sim 0$) relation between $M_{\rm BH}$ and host galaxy stellar mass $M_{\star}$ \citep{cloonan25}. Knowing the masses of the two components of the dual AGN as precisely as possible is important for predicting the gravitational wave signal that would be produced by their inspiral and eventual merger.

\begin{figure}[]
\includegraphics[width=1\linewidth]{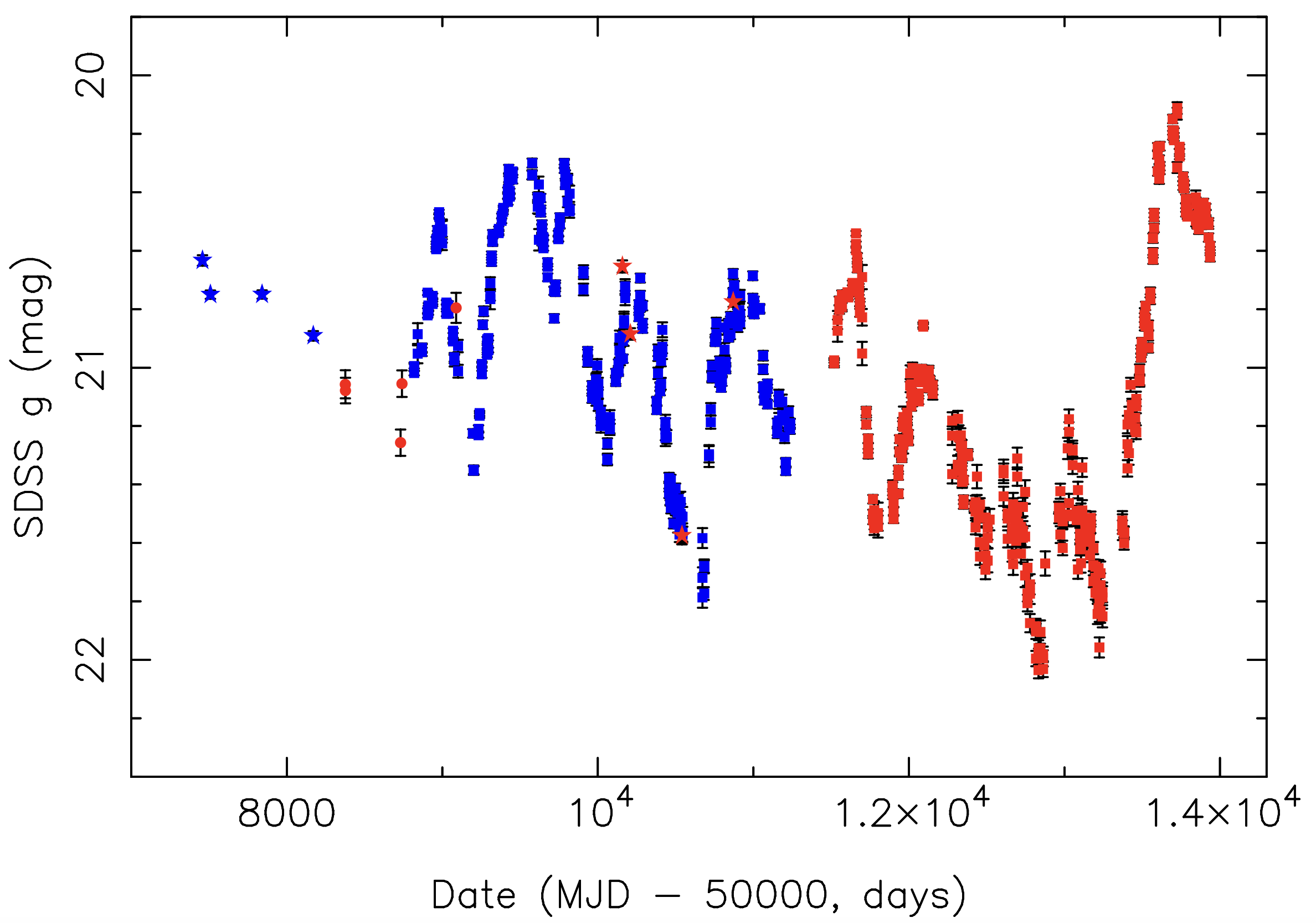}
\caption{\justifying
Light curve combining photometry from archival data from DESI Legacy Imaging Surveys (asterisks) and Pan-STARRS (filled circles), with our NOT monitoring data (filled squares). The lightcurve of image B (red symbols) is shifted by $2700$\,days to match A (blue). A firm time delay with statistically robust upper and lower limits cannot yet be measured, due to the sparsity of the archival data and lack of overlap between the NOT monitoring light curves for the two quasar images. 
The sharp features in the quasar lightcurve and the high amplitude of variability, up to $1.8$\,mag in $g$, make it suitable for high precision time delay cosmography.}
\label{fig:lightcurveshift}
\end{figure}

At the time of writing this article, the baseline of our photometric monitoring campaign at NOT is $2417$\,days, too short to test the time delay prediction presented in \autoref{sec:results} above. However, this baseline can be extended using earlier photometry from archival survey data: In \autoref{fig:lightcurveshift} we have added data points from g-band imaging of the \arcname\ field in the Pan-STARRS \citep{Flewelling20} and the DESI Legacy Imaging Surveys \citep{dey19}.
Even though these additional archival data are too sparse to yield a statistically robust time delay estimate, we illustrate a promising possible fit of $\sim 2700$\,days in \autoref{fig:lightcurveshift}. Both this value and the predicted time delay in \autoref{sec:results} suggest that photometric monitoring is required for another two years to conclusively determine the time delay with the precision required for measurements of the Hubble parameter.

\section{Discussion}\label{sec:discussion}
\subsection{Is \arcname\ a gravitationally lensed \textit{dual} AGN?} 
As we demonstrated in \autoref{sec:galfit}, the host of \arcname\ contains two point-like sources: in addition to the central AGN, it has a second source  
with morphology consistent with a combination of extended emission and an unresolved component. Ground-based observations of \arcname, which do not resolve the two sources, classified \arcname\ as an AGN \citep{2012AJ....144..144B, shu2019}. Since the central AGN dominates the optical light, the ground-based AGN classification is attributed to this component.  

A high spatial-resolution spectrum that isolates the second point-like source could definitively confirm the system as a dual AGN. Absent such data, we can consider and rule out some possible alternative interpretations. 
Surveys for dual AGN outline several possible impostors: 
(1) a chance alignment of a quasar and a star (2) two point sources that are both AGN, but at different redshifts (3) two images of the same gravitationally-lensed quasar. 

The first possibility is easily ruled out: since the candidate secondary AGN appears in both images of the lensed host, it is not an interloper star. Even an extremely unlikely scenario of two interloper stars is ruled out, since the candidate appears in the same position in the source plane projection of the two images: 
According to the lens model, the predicted source positions agree within $0\farcs03$, and a projection of each source to the location of its counter image results with an image plane rms of $0\farcs06$. 
This argument also rules out the second scenario, that the two point sources are at different redshifts: Since lensing deflection depends on the distance of the source, the two images of the second source would not be projected to the same source coordinate had its redshift been different from the primary host. 

% transient
The conditions for the third possibility, a gravitational lensing effect, may already exist: the host is known to be strongly lensed into two images. Could the second point source be a duplicate of the primary quasar? In the intriguing case of the lensed quasar J1721+8842 (``the Einstein Zigzag lens''), \cite{Dux2025} show that what was previously thought to be a lensed dual AGN was actually a result of a compound lens with a second lens plane that generated extra multiple images of a single quasar. Cluster lenses are more complex than galaxy lenses and have a higher lensing cross section, and therefore a higher probability of multiple deflectors along the line of sight \citep[e.g.,][]{bayliss2014}. However, in such lenses the location of the split image would differ between images A and B, as was the case in the ``zigzag'' lens. The consistent source-plane morphology of images A and B of the entire host rules out this rare scenario as well. 

We also reject the possibility that the second point source is a supernova or another short lived stellar transient from its luminosity and time-delay arguments. 
First, we estimate the absolute magnitude of the secondary source as follows. From the \texttt{galfit} decomposition (\autoref{sec:galfit}), we found that the secondary source is 1.3 mag fainter than the central quasar. We calculate the g$'$-band magnitude of image A of the quasar on 2025 Feb 23 (the day of the JWST observation) by linear interpolation of the NOT monitoring data from 2025 Feb 19 and 27, $g'$=21.09 mag. Applying the distance modulus and the magnification at the location of image A of the candidate secondary AGN, $\mu=13.7_{-1.4}^{+1.5}$, results with magnification-corrected absolute magnitude of M(1500\AA)$=-20.8\pm0.1$\,mag.
This is 1-2 mag more luminous than typical supernovae, or longer-lasting ``supernova impostors'' such as Luminous Blue Variables (LBVs). In extreme cases such as Godzilla \citep{Diego2022, Choe2025} such stars may be highly magnified to reach the apparent magnitude of the second point source, but in the case of \arcname\ the critical curves are too far away to produce the extreme magnifications needed for such a scenario.
Second, the time delay between the images of the second point source is of order 6 years (2 years restframe), enough time for most known types of stellar transients to fade away; we clearly detect the secondary point source in both images of the host galaxy, making the transient scenario highly unlikely. 
 
The only alternative to a dual AGN could be that the secondary point-like source is a compact star-forming region, smaller than the lensing-assisted resolving power of JWST. 
Such an unresolved star forming region would be an extreme and interesting object.  
As shown above, the candidate's unlensed UV luminosity is estimated to be M(1500\AA)=$-20.8\pm0.1$\,mag;
Assuming an isotropic magnification (reasonable assumption given the low distortion) of $\sqrt{13.7}$, the NIRCam point spread function translates to approximately 70~pc in the source plane. 
Such an extreme star forming clump would be very similar to the Lyman-continuum emitting clump in the Sunburst galaxy \citep{Rivera-Thorsen2024,mestric2023,Vanzella2022}, which is a very massive, compact star cluster with dynamical mass $M_{\rm dyn} = (9 \pm 1)\times 10^6$\,\msun\ \citep{Rivera-Thorsen2024} and stellar mass $M_*\sim10^7$\,\msun\ \citep{Pascale2023}. The Sunburst clump can be interpreted as a young analog to a star cluster such as Omega Centauri \citep[$(4.05\pm0.1)\times10^6$\,\msun; ][]{DSouza2013} before losing about half its mass to evolutionary dynamic effects \citep{Adamo2024N}. The source in \arcname\ is almost 2 magnitudes brighter \citep{sunburst2017} compared to the Sunburst clump and less magnified \citep{sharon2022}, implying a highly unusual brightness and extreme mass for a compact star forming clump.

\subsection{Context: Dual AGN}\label{sec:context}
A lensed dual AGN at $z=2$ with a physical separation of only $\sim$1.5 kpc would represent the smallest-separation dual AGN known at cosmic noon, an epoch when galaxies and SMBHs are growing most rapidly. 
The sample of known dual AGN -- especially at $z>1$ -- remains small, primarily because of the observational challenge posed by their small angular separations. 
Consequently, the majority of confirmed dual AGN exhibit large physical separations: Although a handful of systems at $z>1$ have been identified (e.g., SDSS J0749+2255 at $z=2.17$; \citealt{YChen2023}), all confirmed cases have separations wider than $\sim$3 kpc. 
The scarcity of systems below the kpc scale underlies the so-called “final-kpc problem” \citep{Amaro-Seoane2023}, wherein the lack of observed close dual AGN hampers our ability to  
study how SMBHs progress toward binary formation and eventual coalescence.

As the progenitors of bound binary SMBHs, close dual AGN are critical for tracing the evolutionary pathway toward the low-frequency gravitational wave sources that are detectable by pulsar timing arrays. \arcname\ may provide rare empirical evidence and help constrain the physical mechanisms and timescales associated with orbital decay and coalescence.  
If confirmed as a dual AGN, further observations of \arcname\ would inform the broader effort to characterize the properties of dual AGN hosts at cosmic noon, which is essential for ongoing blind searches for high-$z$ dual AGN. In particular, the frequency of dual AGN as a function of redshift remains poorly constrained beyond $z>2$ \citep{Sandoval2024}, and its measured value is directly linked to the expected level at which galaxy mergers drive SMBH growth \citep{Foord2024}. Identifying additional dual AGN at this epoch, and measuring the properties of both the SMBHs and the host galaxy, is vital for understanding how the dual AGN fraction evolves across cosmic time and depends on unique merger environment.

\subsection{Implications for Hubble parameter measurement from quasar time delays}\label{sec:H0}
\arcname\ is one of only eight known wide separation lensed quasars. 
Our photometric monitoring reveals the quasar to be strongly variable, with $>1.5$ magnitude changes in brightness over a time scale of one year (\autoref{sec:monitoring}); its brightness and variability makes it an excellent target for time-delay measurement of the Hubble constant \citep{napier2023,birrer2024}. 
%Hubble parameter measurement from quasar time delays: 
Time delay is highly sensitive to the exact location, even within a single galaxy; our lens model predicts that the candidate AGN companion's time delay is 9\% shorter than the central quasar, which, if variable, would add uncorrelated noise to the seeing-limited photometric monitoring lightcurve. This is a systematic error that can be accounted for if the AGN is confirmed and its level of variability measured; if a time delay can be measured independently for the secondary AGN, it can provide a second time delay in the same sight line for a Hubble parameter measurement.

\section{Future Work}\label{sec:future}
\arcname\ was recently approved for follow-up observations with JWST, which will include NIRSpec IFU spectroscopy and two epochs of NIRCam imaging. Prism spectroscopy of the south image of the lensed quasar host will be sensitive to key AGN emission lines, and be used to spectroscopically confirm or refute the secondary point source as an AGN, and estimate the masses of both AGN components. Grating spectroscopy will be used to study the properties of the galaxy as whole, the individual star-forming clumps within it, and gradients of properties in relation to the candidate dual AGN. The two epochs of imaging will quantify the level of variability of the dual AGN components, and add depth and wavelength coverage for a multi-wavelength photometric analysis of the host and refined lens modeling. 
As discussed in \autoref{sec:monitoring}, we expect to see a steep rise in brightness of the trailing image A in 2032/33. This provides a good opportunity for a reverberation mapping mass measurement of the central AGN. A successful reverberation mapping campaign of \arcname\ would yield the first  
precise mass measurement in a dual SMBH beyond a distance of $\sim 30$\,Mpc, where direct dynamical measurements are possible \citep{voggel2022}.  

In a forthcoming paper (E. Solhaug et al. 2026 in prep), we present an analysis of the extended \lya\ emission in \arcname. 

\begin{deluxetable*}{clccccccc} 
\tablecolumns{9} 
\tablecaption{Best-fit lens model parameters \label{tab:lensmodel}} 
\tablehead{\colhead{No. }   & 
            \colhead{Component }   & 
            \colhead{$\Delta$ R.A. ($\arcsec$)}     & 
            \colhead{$\Delta$ Decl. ($\arcsec$)}    & 
            \colhead{$e$}    & 
            \colhead{$\theta$ (deg)}       & 
            \colhead{$r_{\rm core} $ (kpc)} &  
            \colhead{$r_{\rm cut}$ (kpc)}  &  
            \colhead{$\sigma_0$ (km s$^{-1}$)}             } 
\startdata 
1&Cluster halo & \PxA & \PyA & \PeA & \PthetaA & \PrcA & [1500] &\PsigmaA \\
2&BCG & [0] & [0] & [0.14] & [-67.69] & \PrcB & \PcutB  &\PsigmaB\\
3&G1  & [3.51411] & [-4.08600] & [0.46] & [ 30.15] & \PrcC & \PcutC  &\PsigmaC \\
 &L* galaxy  & \nodata & \nodata & \nodata & \nodata & \nodata  &     \Pcutgal &  \Psiggal  \\ 
 \hline
 \multicolumn{9}{l}{Best-fit image plane RMS = \implanerms; reduced $\chi^2$= \reducedchi {; assumed positional uncertainty $\sigma_{\rm pos}=0\farcs12$}} \\
\enddata 
\tablecomments{The coordinates are given in arcseconds relative to [R.A., decl.]=[201.500048, 48.112090].  All the mass components are parameterized as dPIE, with ellipticity expressed as $e=(a^2-b^2)/(a^2+b^2)$. $\theta$ is measured North of West. Statistical uncertainties (95\% confidence interval) are inferred from the MCMC optimization. Parameters in brackets were not optimized. The location and the ellipticity of cluster-member galaxies were kept fixed according to their light distribution, and the other parameters determined through scaling relations (see text). The image plane rms of the best-fit model is \implanerms, and reduced $\chi^2$ is \reducedchi.}
\end{deluxetable*} 

\startlongtable
\begin{deluxetable}{ccccccc}
\tablecaption{Multiply-imaged clumps used as lensing constraints \label{tab:arcs}}
\tablehead{
\colhead{ID} &
\colhead{R.A.} &
\colhead{Decl.} &
\colhead{$z$} &
\colhead{$\mu_{\text{clump}}$} \\[-6pt]
\colhead{} &
\colhead{(J2000, deg)} &
\colhead{(J2000, deg)} &
\colhead{}&
\colhead{} 
}
\startdata
\input{clumpstable}
\enddata
\tablecomments{Clump ID is defined as SCC.I where S is the source ID, C is the clump ID, and I is the multiple image number. Clumps the quasar host are labeled as 1*.1 for clumps in image B and 1*.2 for clumps in image A. The central quasar and the secondary AGN candidate are designated as clumps 0 and 1, respectively. Predicted magnifications are measured from the best-fit model at the center of each clump. Magnification uncertainties are 1$\sigma$, measured from the MCMC sampling. The model-predicted redshifts are $z_{2,\rm{model}}=$\PzB\ and $z_{4,\rm{model}}=$\PzD\ (95\% confidence interval statistical uncertainty).}
\end{deluxetable}

%% Please use the acknowledgment and contribution environments. This will 
%% be anonomyized when the "anonymous" style option is used. 
\begin{acknowledgments}

%HST
This research is based on observations made with the NASA/ESA Hubble Space Telescope obtained from the Space Telescope Science Institute, which is operated by the Association of Universities for Research in Astronomy, Inc., under NASA contract NAS 5–26555. These observations are associated with program HST-GO-17726 (Cycle 32).
%JWST
This work is based on observations made with the NASA/ESA/CSA James Webb Space Telescope. The data were obtained from the Mikulski Archive for Space Telescopes at the Space Telescope Science Institute, which is operated by the Association of Universities for Research in Astronomy, Inc., under NASA contract NAS 5-03127 for JWST. These observations are associated with program JWST-GO-06675 (Cycle 3).
% Funding
Support for programs JWST-GO-06675 and HST-GO-17726 was provided by NASA through grants from the Space Telescope Science Institute, which is operated by the Association of Universities for Research in Astronomy, Inc., under NASA contract NAS 5-03127.

% Keck
Some of the data presented herein were obtained at Keck Observatory, which is a private 501(c)3 non-profit organization operated as a scientific partnership among the California Institute of Technology, the University of California, and the National Aeronautics and Space Administration. The Observatory was made possible by the generous financial support of the W. M. Keck Foundation.
The authors wish to recognize and acknowledge the very significant cultural role and reverence that the summit of Maunakea has always had within the Native Hawaiian community. We are most fortunate to have the opportunity to conduct observations from this mountain.
% Montage
This research made use of Montage. It is funded by the National Science Foundation under Grant Number ACI-1440620, and was previously funded by the National Aeronautics and Space Administration's Earth Science Technology Office, Computation Technologies Project, under Cooperative Agreement Number NCC5-626 between NASA and the California Institute of Technology.

% NOT
This paper is partially based on observations made with the Nordic Optical Telescope, owned in collaboration with the University of Turku and Aarhus University, and operated jointly by Aarhus University, the University of Turku and the University of Oslo, representing Denmark, Finland and Nor- way, the University of Iceland and Stockholm University at the Observatorio del Roque de los Muchachos, La Palma, Spain, of the Instituto de Astrofisica de Canarias. The data presented here were obtained in part with ALFOSC, which is provided by the Instituto de Astrofisica de Andalucia (IAA) under a joint agreement with the University of Copenhagen and NOT.

% LEGACY
The Legacy Surveys consist of three individual and complementary projects: the Dark Energy Camera Legacy Survey (DECaLS; Proposal ID \#2014B-0404; PIs: David Schlegel and Arjun Dey), the Beijing-Arizona Sky Survey (BASS; NOAO Prop. ID \#2015A-0801; PIs: Zhou Xu and Xiaohui Fan), and the Mayall z-band Legacy Survey (MzLS; Prop. ID \#2016A-0453; PI: Arjun Dey). DECaLS, BASS, and MzLS together include data obtained, respectively, at the Blanco telescope, Cerro Tololo Inter-American Observatory, NSF's NOIRLab; the Bok telescope, Steward Observatory, University of Arizona; and the Mayall telescope, Kitt Peak National Observatory, NOIRLab. Pipeline processing and analyses of the data were supported by NOIRLab and the Lawrence Berkeley National Laboratory (LBNL). The Legacy Surveys project is honored to be permitted to conduct astronomical research on Iolkam Du’ag (Kitt Peak), a mountain with particular significance to the Tohono O'odham Nation.

%Pan-STARRS
The Pan-STARRS1 Surveys (PS1) have been made possible through contributions of the Institute for Astronomy, the University of Hawaii, the Pan-STARRS Project Office, the Max-Planck Society and its participating institutes, the Max Planck Institute for Astronomy, Heidelberg and the Max Planck Institute for Extraterrestrial Physics, Garching, Johns Hopkins University, Durham University, the University of Edinburgh, Queen’s University Belfast, the Harvard-Smithso- nian Center for Astrophysics, the Las Cumbres Observatory Global Telescope Network Incorporated, the National Central University of Taiwan, the Space Telescope Science Institute, the National Aeronautics and Space Administration under Grant No. NNX08AR22G issued through the Planetary Science Division of the NASA Science Mission Directorate, the National Science Foundation under Grant No. AST-1238877, the University of Maryland, and Eotvos Lorand Univer- sity (ELTE).
\end{acknowledgments}

%\begin{contribution}
%%This section gives authors the space to recognize author contributions. The text inside this environment is NOT counted towards the total word quanta. 

%Author contribution

%% Authors can use the Contributor Role Taxonomy (CRediT) at
%% for ideas on how write a good statement tailored to their needs.

%\end{contribution}

\facilities{JWST (NIRCam), HST (ACS, WFC3), Keck:II (KCWI), NOT (ALFOSC)}

\software{Drizzlepac \citep{drizzlepac,astrodrizzle}, JWST Pipeline ver 1.16.0 \citep{Bushouse.ver1.16.0}, Source Extractor \citep{sextractor}, \lenstool\ \citep{jullo07}, MAAT \citep{Ofek2014}}

\bibliography{bib}{}
\bibliographystyle{aasjournalv7}

\end{document}

%% file: clumpstable.tex
10.1 & 201.496639 & 48.115591 & \zqso & $9.6_{-1.0}^{+0.9}$  \\ 
10.2 & 201.500745 & 48.110421 & & $16.9_{-1.9}^{+1.4}$ \\ 
11.1 & 201.496719 & 48.115518 & & $10.6_{-1.2}^{+1.0}$ \\ 
11.2 & 201.500578 & 48.110282 & & $13.7_{-1.4}^{+1.5}$ \\ 
12.1 & 201.496812 & 48.115613 & & $9.9_{-1.0}^{+1.0}$ \\ 
12.2 & 201.500607 & 48.110403 & & $14.1_{-1.5}^{+1.4}$ \\ 
13.1 & 201.495886 & 48.115333 & & $10.6_{-1.3}^{+0.8}$ \\ 
13.2 & 201.501377 & 48.110389 & & $21.3_{-3.8}^{+0.3}$ \\ 
14.1 & 201.496436 & 48.115493 & & $10.1_{-1.1}^{+1.0}$ \\ 
14.2 & 201.500864 & 48.110339 & & $20.0_{-2.6}^{+1.2}$ \\ 
15.1 & 201.496050 & 48.115508 & & $8.8_{-0.9}^{+0.9}$ \\ 
15.2 & 201.501294 & 48.110575 & & $17.9_{-2.9}^{+0.3}$ \\ 
16.1 & 201.496194 & 48.115409 & & $10.6_{-1.3}^{+0.9}$ \\ 
16.2 & 201.501049 & 48.110310 & & $24.1_{-3.8}^{+0.9}$ \\ 
17.1 & 201.496182 & 48.115488 & & $9.5_{-1.1}^{+0.9}$ \\ 
17.2 & 201.501156 & 48.110459 & & $21.3_{-3.2}^{+0.7}$ \\ 
18.1 & 201.496018 & 48.115364 & & $10.7_{-1.4}^{+0.9}$ \\ 
18.2 & 201.501224 & 48.110335 & & $24.3_{-4.2}^{+0.6}$ \\ 
19.1 & 201.496821 & 48.115514 & & $11.0_{-1.3}^{+1.0}$ \\ 
19.2 & 201.500482 & 48.110254 & & $11.5_{-1.1}^{+1.5}$ \\ 
110.1 & 201.497263 & 48.115727 & & $9.9_{-1.1}^{+1.0}$ \\ 
110.2 & 201.500408 & 48.110500 & & $11.3_{-1.0}^{+1.1}$ \\ 
111.1 & 201.497417 & 48.115775 & & $9.8_{-1.0}^{+1.0}$ \\ 
111.2 & 201.500336 & 48.110550 & & $10.8_{-1.0}^{+1.0}$ \\ 
112.1 & 201.497390 & 48.115664 & & $10.7_{-1.1}^{+1.0}$ \\ 
112.2 & 201.500286 & 48.110367 & & $8.9_{-0.8}^{+1.2}$ \\ 
113.1 & 201.496878 & 48.115661 & & $9.6_{-1.0}^{+0.9}$ \\ 
113.2 & 201.500598 & 48.110457 & & $14.1_{-1.4}^{+1.4}$ \\ 
114.1 & 201.496041 & 48.115342 & & $11.3_{-1.5}^{+0.9}$ \\ 
114.2 & 201.501159 & 48.110281 & & $26.4_{-4.6}^{+0.7}$ \\ 
115.1 & 201.496327 & 48.115641 & & $8.4_{-0.9}^{+0.9}$ \\ 
115.2 & 201.501149 & 48.110702 & & $36.0_{-4.5}^{+2.0}$ \\ 
115.3 & 201.501298 & 48.110896 & & $39.1_{-19.6}^{+95.1}$ \\ 
115.4 & 201.500899 & 48.110978 & & $35.1_{-6.1}^{+2.7}$ \\ 
116.1 & 201.496642 & 48.115683 & & $8.8_{-0.9}^{+0.9}$ \\ 
116.2 & 201.500751 & 48.110519 & & $17.7_{-1.9}^{+1.6}$ \\ 
117.1 & 201.496306 & 48.115480 & & $9.9_{-1.1}^{+0.9}$ \\ 
117.2 & 201.500999 & 48.110371 & & $21.8_{-3.1}^{+1.0}$ \\ 
118.1 & 201.496240 & 48.115435 & & $10.3_{-1.2}^{+0.9}$ \\ 
118.2 & 201.501035 & 48.110341 & & $22.9_{-3.5}^{+0.9}$ \\ 
119.1 & 201.496674 & 48.115785 & & $8.2_{-0.8}^{+0.9}$ \\ 
119.2 & 201.500606 & 48.111091 & & $16.0_{-2.9}^{+0.6}$ \\ 
\hline
20.1 & 201.499793 & 48.115700 & \nodata & $13.5_{-1.3}^{+0.9}$  \\ 
20.2 & 201.499181 & 48.110517 & & $13.8_{-1.9}^{+0.5}$ \\ 
21.1 & 201.500729 & 48.115454 & & $22.3_{-2.5}^{+0.6}$ \\ 
21.2 & 201.498604 & 48.110517 & & $17.5_{-3.0}^{+0.4}$ \\ 
22.1 & 201.500018 & 48.115613 & & $15.6_{-1.5}^{+1.0}$ \\ 
22.2 & 201.499011 & 48.110452 & & $17.3_{-2.8}^{+0.5}$ \\ 
23.1 & 201.501189 & 48.115236 & & $39.0_{-6.1}^{+0.2}$ \\ 
23.2 & 201.498164 & 48.110506 & & $16.5_{-2.4}^{+0.7}$ \\ 
24.1 & 201.503448 & 48.114213 & & $92.6_{-26.7}^{+14.7}$ \\ 
24.2 & 201.504190 & 48.113466 & & $34.6_{-2.4}^{+18.5}$ \\ 
24.3 & 201.504694 & 48.112682 & & $29.4_{-2.7}^{+3.3}$ \\ 
\hline
31.1 & 201.494069 & 48.112713 & 2.6661 & $14.3_{-1.7}^{+2.9}$  \\ 
31.2 & 201.503366 & 48.113043 & & $12.6_{-1.4}^{+1.3}$ \\ 
32.1 & 201.494099 & 48.112822 & & $14.3_{-1.7}^{+2.8}$ \\ 
32.2 & 201.503482 & 48.112991 & & $13.1_{-1.4}^{+1.4}$ \\ 
\hline
4.1 & 201.495747 & 48.114830 & \nodata & $15.6_{-3.4}^{+0.1}$  \\ 
4.2 & 201.500662 & 48.111589 & & $6.0_{-1.7}^{+0.1}$ \\ 